\documentclass[twocolumn]{aastex631}
\usepackage{amsmath,needspace}

\shortauthors{Sun et al.}
\journalinfo{Draft for the Astrophysical Journal Supplement Series}

\graphicspath{{./}{figures/}}

\begin{document}

\defcitealias{Vasiliev2021}{V21}

\title{The SpecCLIP Gaia DR4 Catalog IV: A Large Catalog of Distant Halo Red Giant Branch Stars}

\newcommand{\KIAA}{\affiliation{Kavli Institute for Astronomy and Astrophysics,
Peking University, Beijing 100871, China}}
\newcommand{\DoA}{\affiliation{Department of Astronomy, School of Physics,
Peking University, Beijing 100871, China}}
\newcommand{\UCAS}{\affiliation{School of Astronomy and Space Science, University of Chinese Academy of Sciences, Beijing 101408, People's Republic of China}}
\newcommand{\NAOC}{\affiliation{National Astronomical Observatories, Chinese
Academy of Sciences, 20A Datun Road, Beijing 100101, China}}
\newcommand{\SJTU}{\affiliation{Department of Astronomy, School of Physics and
Astronomy, Shanghai Jiao Tong University, 800 Dongchuan Road, Shanghai 200240,
China}} \newcommand{\IFAA}{\affiliation{Institute for Frontiers in Astronomy and
Astrophysics, Beijing Normal University, Beijing 102206, China}}
\newcommand{\KLDM}{\affiliation{State Key Laboratory of Dark Matter Physics,
School of Physics and Astronomy, Shanghai Jiao Tong University, Shanghai 200240,
China}} \newcommand{\ND}{\affiliation{Department of Physics and Astronomy,
University of Notre Dame, Notre Dame, IN 46556, USA}}
\newcommand{\JINA}{\affiliation{Joint Institute for Nuclear Astrophysics --
Center for the Evolution of the Elements (JINA-CEE), USA}}
\newcommand{\JHU}{\affiliation{Department of Physics and Astronomy, Johns
Hopkins University, Baltimore, MD 21218, USA}}

\correspondingauthor{Yang Huang, Huawei Zhang}
\email{huangyang@ucas.ac.cn, zhanghw@pku.edu.cn}

\author[0000-0002-9796-1507]{Shenglan Sun}\DoA\KIAA

\author[0000-0003-3250-2876]{Yang Huang}\UCAS\NAOC

\author[0009-0007-5610-6495]{Hongrui Gu}\UCAS\NAOC

\author[0009-0008-7479-0742]{Bowen Zhang}\NAOC\UCAS

\author{Qikang Feng}\DoA\KIAA

\author[0009-0006-7556-8401]{Chuanjie Zheng}\UCAS

\author[0000-0002-8328-1447]{Xiaosheng Zhao}\JHU

\author[0009-0008-5286-1060]{Shunhong Deng}\UCAS

\author[0000-0002-8669-5370]{Dongwei Fan}
\NAOC
\affiliation{National Astronomical Data Center, 20A Datun Road, Beijing 100101, People’s Republic of China}

\author[0000-0003-4573-6233]{Timothy C. Beers}
\affiliation{Department of Physics and Astronomy, University of Notre Dame, Notre Dame, IN 46556, USA}
\affiliation{Joint Institute for Nuclear Astrophysics—Center for the Evolution of the Elements (JINA-CEE), USA}

\author[0000-0002-7727-1699]{Huawei Zhang}\DoA\KIAA

\begin{abstract}
We present a large catalog of distant halo red giant branch (RGB) candidates at
$|b|>20^\circ$ by combining SpecCLIP stellar parameters with synthetic
Pan-STARRS1 (PS1) photometry that we derive from the same Gaia Data Release 4
(DR4) XP spectra. From 1,455,903,019 sources in the SpecCLIP DR4 catalog,
we select metal-poor RGB candidates using
$[\mathrm{Fe/H}]<-1$, $\log g_{\rm SpecCLIP}<3$, and a mean XP
signal-to-noise ratio above 15. Relative to spectroscopic giants, the purity and completeness are 97.9\% and 93.7\% for APOGEE DR19
and 99.5\% and 83.7\% for GALAH DR4. We derive distances from metallicity-dependent
empirical RGB fiducials in the PS1 system and validate the scale using
22 globular clusters, Sagittarius stream RGB stars, and published halo
giant distance catalogs. The released catalog is restricted to stars
with heliocentric distances $d_{\rm PHOT}>10$~kpc and contains 740,054 stars
with positions, proper motions, surface gravities, metallicities, and
distance estimates. Of these, 204,196 have radial velocities. The expanded coverage of Gaia DR4 XP spectra adds 313,114 RGB
candidates to the 426,940 matched to the DR3 XP catalog.
The catalog extends well into the outer halo, with 937 candidates
beyond 100~kpc and distances reaching
$\sim230$~kpc. Cross-matches with published catalogs recover 7,234 Sagittarius
stream candidates and 846 stars associated with 45 known stellar streams. The
catalog provides broad coverage of both Galactic hemispheres and will be useful
for mapping halo substructure, selecting distant spectroscopic targets, and
assembling chemodynamical samples for studies of the Galaxy's assembly history
and mass distribution.
\end{abstract}


\section{Introduction} 
The outer regions of the Milky Way provide a uniquely sensitive laboratory for
reconstructing the Galaxy's assembly history and present-day gravitational
potential \citep{Helmi2020, Brooks2026}. Stellar debris from past accretion
events can remain only partially phase-mixed at large Galactocentric radii,
where the dynamical times are long, enabling the detection of streams, shells,
and other substructures that encode the timing, mass spectrum, and orbital
properties of the Milky Way's mergers \citep{Bonaca2025}. At the same time,
measurements of the outer halo kinematics inform the mass profile of the Galaxy
\citep{Bird2022} and the degree to which the halo is perturbed by massive
satellites \citep{Yaaqib2024, Brooks2026}. Progress in these directions has long
been limited by the scarcity of well-characterized tracers beyond tens of
kiloparsecs, where parallaxes are ineffective and spectroscopy becomes
observationally expensive.

The fourth data release of the \textit{Gaia} mission
\citep[DR4;][]{GaiaMission2016,GaiaDR4} extends the astrometric time baseline
from 34 to 66 months \citep{Gaia2023,HernandezDR4}, substantially improving
proper-motion precision. This improvement is particularly valuable for
studies of the outer Galactic halo, enabling more precise characterization
of stellar kinematics, identification of tidal substructures, and tighter
constraints on the Galactic gravitational potential. Recent examples include
the discovery of the Beas stream \citep{ShippBeas2026} and systematic
searches for stellar streams across the high-latitude southern sky
\citep{FergusonWayfinding2026} by combining DR4 proper motions with deep
ground-based photometry. Proper motions, however, measure only angular
velocities. The improved proper-motion precision does not necessarily
translate into equally precise transverse velocities, as distance
uncertainties can become a dominant source of velocity errors at large
distances. Accurate distance estimates for outer-halo tracers, particularly
beyond the reach of reliable trigonometric parallaxes, are therefore
essential for fully exploiting the astrometric capabilities of
\textit{Gaia} DR4.

Luminous red giant branch (RGB) stars are among the most powerful tracers of the
distant halo. Their high luminosities allow them to be detected to large
distances with modern wide-field imaging surveys, and their intrinsic colors and
magnitudes can be used to estimate distances when metallicity
information is available \citep{Xue2014,Huang2019,Zhanglan2023}. 

Over the past decade, this metallicity-dependent color--magnitude approach has
been developed along two main lines. On the one hand, classical spectroscopic
catalogs of halo K giants used spectroscopic metallicities together with
broadband photometry to derive distances based on empirical RGB fiducials and
probabilistic inference, establishing a robust framework for RGB distance
estimation \citep{Xue2014, Zhanglan2023}. On the other hand, a series of recent
works \citep{Huang2022, Huang2023, Huang2024, Huang2026} have extended this idea
to narrow/medium-band photometric surveys, including SMSS \citep{Wolf2018},
SAGES \citep{Zheng2018,Fan2023}, and J/S-PLUS \citep{Cenarro2019,Mendes2019}. In
such surveys, metallicities can be inferred from photometric colors through
calibrations based on spectroscopic training samples. The inferred metallicities
are then combined with empirical RGB relations to estimate distances. These efforts have demonstrated the promise of empirical RGB distance estimation for distant halo stars.

However, the existing spectroscopic and narrow/medium-band photometric surveys
are not all-sky, and distances derived in different photometric systems can be
affected by non-negligible systematic differences between photometric systems. In addition, RGB selection
in photometric surveys still relies heavily on empirical classification, leaving
room for improvement in sample purity, especially for large catalog
applications.

Recent advances in deriving stellar labels from \textit{Gaia} BP/RP (XP) spectra \citep{Andrae2023,Zhangxiangyu2023,Khalatyan2024} have opened up new opportunities for characterizing stellar populations across the entire sky. \citet{Zhao2025} introduced SpecCLIP, a framework that learns a shared representation of \textit{Gaia} XP and low-resolution LAMOST spectra from stars observed by both surveys. By exploiting the information learned from these paired spectra, SpecCLIP enables the inference of stellar atmospheric parameters and chemical abundances from XP spectra alone. With mean XP spectra available for approximately 1.8 billion sources \citep{GaiaDR4,MontegriffoXP2026}, \textit{Gaia} DR4 provides an unprecedented opportunity to identify and characterize distant stars in the Galactic halo. Two stellar parameters inferred from XP spectra are particularly valuable for this purpose: surface gravity, which allows luminous giants to be distinguished from foreground dwarfs, and metallicity, which provides a key constraint on the absolute magnitude of a star at a given color along the red giant branch (RGB).

The present work is part of the \textit{SpecCLIP Gaia DR4 Catalog} series. In the first paper of this series (Paper~I, submitted), Gu et al. apply SpecCLIP to \textit{Gaia} DR4 XP spectra and present a large-scale catalog of stellar atmospheric parameters and chemical abundances. Building on this catalog, several companion papers aim to derive additional stellar physical parameters and characterize the three-dimensional distribution of interstellar dust. Deng et al. (Paper~II, submitted) infer stellar distances from \textit{Gaia} parallaxes using SpecCLIP-informed priors. Feng et al. (Paper~III, submitted) derive stellar ages, masses, and radii, together with refined estimates of effective temperatures and surface gravities, through isochrone fitting based on stellar evolutionary models. Zhang et al. (Paper~V, submitted) construct a three-dimensional dust reddening map of the Milky Way.

In this paper (Paper~IV), we use the surface gravities and metallicities
from Paper~I to construct a catalog of distant halo RGB candidates.
At the distances of interest here, the uncertainty in a Gaia parallax
can exceed the parallax itself. We therefore estimate distances from
the position of each star on a metallicity-dependent RGB fiducial. This approach requires photometry on the same system as the fiducials.
The XP spectra allow us to synthesize Pan-STARRS1 (PS1) magnitudes
\citep{PS12016,Tonry2012} over both Galactic hemispheres, including
regions outside the footprint of the ground-based survey.
We combine the resulting
photometric distances with DR4 astrometry and compile radial velocities
from Gaia and ground-based spectroscopic surveys to study the spatial
distribution and kinematics of the distant halo.

The paper is structured as follows. In Section~\ref{sec:data}, we describe the
input datasets used in this work. Section~\ref{sec:sample} presents the
construction of the high-purity RGB sample by cutting the XP-based surface
gravities. Section~\ref{sec:distance} describes the distance estimation method.
In Section~\ref{sec:validation}, we validate the distance measurements.
In Section~\ref{sec:xp_rgb_catalog}, we present the final XP-based RGB catalog and summarize its spatial and kinematic properties. Section~\ref{sec:showcase_substructures} illustrates the capability of the catalog to trace known halo substructures. Finally, Section~\ref{sec:summary} summarizes our main results.

\section{Data} \label{sec:data} 
\subsection{Gaia XP Stellar Parameters from
SpecCLIP}\label{subsec:specclip} 
We adopt the surface gravities and metallicities from the SpecCLIP
Gaia DR4 catalog of Paper~I. The underlying SpecCLIP framework was
introduced by \citet{Zhao2025}. It uses a CLIP-style contrastive
objective \citep{Radford2021} to align representations of spectra
from different instruments. Auxiliary decoders preserve information
specific to each type of spectrum and enable translation between
spectral representations.

For DR4, Gu et al. (Paper~I) kept the pretrained XP encoder fixed
and retrained the multilayer perceptrons that predict stellar labels
from its 768-dimensional output. They matched the reference stars of
\citet{Zhao2025} to DR4 XP spectra and extended the training sample
to cool stars with M dwarfs and giants from LAMOST DR13. For each star, Paper~I
adopts the median of three network predictions for each label,
including $\log g_{\rm SpecCLIP}$ and $[\mathrm{Fe/H}]_{\rm CLIP}$.

Paper~I tests the atmospheric parameters against GALAH DR4 and
LAMOST DR9 DD-Payne spectroscopy and examines the metallicity scale
using star clusters, wide binaries, and metal-poor stars in the
Pristine survey. We use the mean XP signal-to-noise ratio,
$\mathrm{S/N}_{\rm XP}$ (\texttt{xp\_snr\_mean}), defined in Paper~I
as the average of the median signal-to-noise ratios over 400--630
and 650--900~nm.

We use the full catalog of 1,455,903,019 sources to test our
surface-gravity selection over the entire range of $\log g_{\rm SpecCLIP}$
(Section~\ref{sec:sample}). Both the gravity comparison and the RGB sample
require $[\mathrm{Fe/H}]_{\rm CLIP}<-1$ and $\mathrm{S/N}_{\rm XP}>15$.
Only the latter requires $\log g_{\rm SpecCLIP}<3$.

In Section~\ref{subsec:likelihood}, we use the individual metallicity uncertainties from Paper~I to evaluate the likelihoodfor absolute magnitude.
These uncertainties
follow the empirical relations for the corresponding luminosity
and metallicity class. We use the Gaia DR4 \texttt{source\_id} to associate
each star with its astrometry. 

\subsection{Synthetic Pan-STARRS1 Photometry from Gaia XP Spectra}\label{subsec:xpsp}
We derived synthetic Pan-STARRS1 $g_{\rm P1}$, $r_{\rm P1}$, and
$i_{\rm P1}$ AB magnitudes from Gaia DR4 BP/RP mean spectra following
\citet{GaiaXPPhot2023} and \citet{BellazziniDR4}. We used the passband
integration matrices provided by \href{https://doi.org/10.5281/zenodo.24749625}{GaiaXPy v3.0.0} \citep{GaiaXPy2026} for the
\texttt{DR4\_PanSTARRS1} system and applied the recommended input
corrections without truncating the XP coefficients. We propagated
the full covariance matrices of the BP and RP spectral coefficients
through the passband integrations and applied the magnitude-dependent
uncertainty corrections provided by GaiaXPy.

We use the dereddened $g-i$ color
and $i$ magnitude to estimate distances and retain $r$ in the catalog.
The synthetic magnitudes include foreground extinction, which we
correct for as described in Section~\ref{sec:sample}. This procedure gives us a uniform
realization of the PS1 system across the sky and avoids combining
ground-based fields with different photometric zero points \citep{Xiao2022}.

To quantify the gain in XP coverage, we match the 740,054 stars in
the released catalog to the nearest entry in the DR3 XP catalog within $1\arcsec$. We use the DR4 and DR3 positions at J2017.5
and J2016.0, respectively, without propagating proper motions between
epochs. We find 426,940 matches. The expanded DR4 XP coverage thus adds
313,114 candidates (42.3\% of the released sample) relative to a selection
requiring a DR3 XP match. The epoch difference can lead to missed matches
for stars with large proper motions, and crowding can make the
association ambiguous.

\begin{figure}[!htbp]
	\centering
	\includegraphics[width=\linewidth,height=0.68\textheight,keepaspectratio]{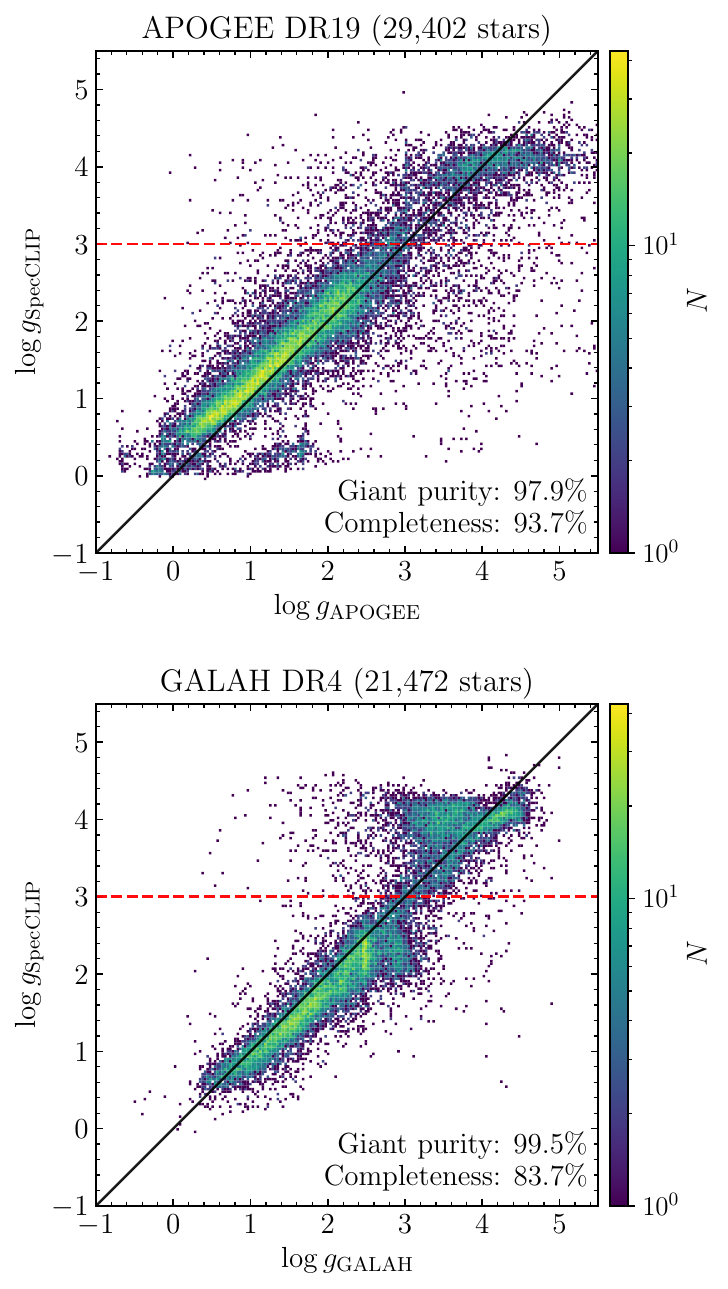}
\caption{Comparison of SpecCLIP surface gravities (vertical axis) with
survey values (horizontal axis) from APOGEE DR19 (top)
and GALAH DR4 (bottom) for stars with $[\mathrm{Fe/H}]_{\rm CLIP}<-1$
and $\mathrm{S/N}_{\rm XP}>15$. The color scale gives the number
of stars per bin. The solid line marks equality, and the red dashed
line marks the selection boundary $\log g_{\rm SpecCLIP}=3$.
We report giant purity and completeness relative to
$\log g_{\rm spec}<3.5$ in each panel. The counts and statistics
include 140 APOGEE stars with $\log g_{\rm APOGEE}>5.5$ beyond
the horizontal axis limit.}
	\centering
	\label{fig:logg}
\end{figure}

\needspace{8\baselineskip}
\section{RGB Sample Construction}\label{sec:sample}
We use the full range of SpecCLIP surface gravities to test
how reliably a gravity cut selects giants. We compare the XP estimates
with APOGEE DR19 \citep{apogeedr19} and GALAH DR4 \citep{galahdr4}.
For each survey we retain the first finite spectroscopic gravity for
each valid Gaia DR3 identifier. We use the corresponding DR3 coordinates
when available and the survey coordinates otherwise. We match each
DR4 source to the nearest reference star within $1\arcsec$.

For this comparison we require $[\mathrm{Fe/H}]_{\rm CLIP}<-1$ and
$\mathrm{S/N}_{\rm XP}>15$, with no cut on either surface gravity.
If several DR4 sources satisfy these criteria for one reference star,
we retain the closest match. Figure~\ref{fig:logg} shows the resulting
29,402 APOGEE and 21,472 GALAH matches. The scatter around the line of
equality allows some dwarfs to enter a sample selected by XP gravity.
To limit this contamination we adopt $\log g_{\rm SpecCLIP}<3$ for RGB
candidates.

We define a spectroscopic giant by $\log g_{\rm spec}<3.5$.
Purity is the fraction of XP-selected stars that are spectroscopic
giants. Completeness is the fraction of all spectroscopic giants in
the matched sample recovered by the XP cut. In APOGEE, 24,291 stars
meet both criteria, out of 24,800 selected by XP and 25,922
spectroscopic giants. The resulting purity is 97.9\% and the
completeness is 93.7\%. In GALAH, 14,694 stars meet both criteria,
out of 14,775 selected by XP and 17,562 spectroscopic giants, giving
a purity of 99.5\% and a completeness of 83.7\%. Of the spectroscopic giants missed by the XP cut, 776 in APOGEE
and 2,065 in GALAH have $\log g_{\rm SpecCLIP}\geq3.5$.

These fractions describe the gravity selection within each matched
sample. APOGEE supplied some of the training labels for surface
gravity in Paper~I, so the APOGEE comparison may include training
stars. The gravity cut alone cannot distinguish RGB stars from
other low-gravity populations.

To construct the distance catalog, we select stars with
$[\mathrm{Fe/H}]_{\rm CLIP}<-1$, $\mathrm{S/N}_{\rm XP}>15$, and
$\log g_{\rm SpecCLIP}<3$. We use the astrometric measurements
associated with each DR4 source identifier.

We restrict the sample to high Galactic latitudes, $|b|>20^\circ$, and
require \texttt{ruwe} $<1.4$. Following the parallax reliability
criteria of \citet[Section~5.1]{Huang2022}, we exclude nearby sources
with well-measured parallaxes. We retain stars with
$\varpi<0.167~{\rm mas}$ or, for positive parallaxes,
$\sigma_\varpi/\varpi>0.25$. We use the reported DR4 parallaxes
before any zero-point adjustment. Small parallaxes favor distant
sources, although a large fractional parallax uncertainty alone does
not establish a large distance. These cuts leave a parent sample of
1,716,611 stars. In DR4, the standard astrometric solution fits a pseudocolor
along with position, parallax, and proper motion \citep{HernandezDR4}.
All of these stars have this solution
(\texttt{astrometric\_params} $=95$) and a finite effective wavenumber.
All have the photometry needed for a distance estimate and yield finite
positive fiducial distances.

To correct for interstellar extinction, we use the \citet{SFD98} reddening map
and adopt the PS1-band extinction coefficients from Table~3 of
\citet{Zhang2023}, $R(g_{\rm PS})=3.248$ and $R(i_{\rm PS})=1.791$, where $A_b =
R(b)\,E(B-V)$. The dereddened magnitudes are then
\begin{equation}
g_{\mathrm{PS},0} = g_{\mathrm{PS}} - R(g_{\rm PS})E(B-V),
\end{equation}
\begin{equation}
i_{\mathrm{PS},0} = i_{\mathrm{PS}} - R(i_{\rm PS})E(B-V).
\end{equation}
\needspace{6\baselineskip}
\section{Distance Estimation}\label{sec:distance} Our distance estimates follow
the empirical color--magnitude fiducial framework adopted in \citet[][see their Section~4.4]{Huang2019}, which is closely related to the probabilistic K giant
distance method of \citet{Xue2014}. In \citet{Huang2019}, the cluster fiducials
are defined in the PS1 system and are subsequently transformed into the
SkyMapper \citep{Wolf2018} system for application to SkyMapper photometry. In
this work, we use synthetic PS1 photometry from DR4 XP spectra and therefore use the \citet{Huang2019} cluster fiducials
directly in their native PS1 form, without any additional photometric
transformation.

\subsection{Color--magnitude fiducials}\label{subsec:fiducial} Our RGB distance
estimation is anchored to the six cluster fiducial sequences constructed by
\citet{Huang2019} in the PS1 photometric system. To obtain a dense and uniformly
sampled set of RGB reference sequences, we expand the six cluster fiducials of
\citet{Huang2019} onto a two-dimensional grid in absolute magnitude and
metallicity. Specifically, we model the fiducial color as a smooth quadratic
function $c(M_{i,0},[\mathrm{Fe/H}])$, where $c$ denotes the dereddened color
$(g-i)_{0}=g_{\mathrm{PS},0}-i_{\mathrm{PS},0}$, and $M_{i,0}$ is the dereddened
absolute magnitude in the $i$ band. We interpolate the function on a regular
mesh with $[\mathrm{Fe/H}]$ spanning $-$2.50 to $+$0.50 in steps of 0.1 dex, and $M_{i,0}$
spanning $-$3.99 to 4.25 in steps of 0.01 mag. This procedure yields 31
fiducial sequences in different metallicity bins, which are adopted as the empirical RGB
loci in the likelihood-based distance inference below.

\subsection{Likelihood for absolute magnitude}\label{subsec:likelihood} For each
star, we start from its dereddened color $(g-i)_0$ and its metallicity estimate
$[\mathrm{Fe/H}]$ from SpecCLIP, together with the associated uncertainties. We then
evaluate, for a trial absolute magnitude $M_{i,0}$, the likelihood that the star
lies on the interpolated RGB fiducial grid. Following \citet{Huang2019}, we
treat $(g-i)_0$ and $[\mathrm{Fe/H}]$ as independent Gaussian observables, and define a
likelihood of the form
\begin{equation}
\begin{aligned}
\mathcal{L}(M_{i,0}) &\propto \sum_j
\exp\left[-\frac{(c_0-c_{{\rm fid},j})^2}{2\sigma_c^2}\right]\\
&\quad\times\exp\left[-\frac{(Z-Z_j)^2}{2\sigma_Z^2}\right],
\end{aligned}
\end{equation}
where $c_0$ is the measured dereddened color,
$Z=[\mathrm{Fe/H}]$, $Z_j$ denotes a grid metallicity,
$\sigma_Z=\sigma_{\rm [Fe/H]}$, and $c_{{\rm fid},j}$ denotes the fiducial color corresponding to $(M_{i,0},Z_j)$
on the interpolated grid. We take $\sigma_c$ to be the
quadrature sum of the $g$ and $i$ photometric uncertainties and use
\texttt{feh\_unc} for $\sigma_{\rm [Fe/H]}$, with floors of 0.001 mag
and 0.001 dex, respectively. These uncertainties exclude errors in
the extinction correction. As in \citet{Huang2019}, we do not impose informative
priors on the RGB luminosity function or metallicity distribution at this stage
and adopt a uniform prior, so that the posterior is proportional to
$\mathcal{L}(M_{i,0})$. From the resulting one-dimensional posterior
$p(M_{i,0})$, we use the peak absolute magnitude and the dereddened
apparent magnitude $i_0$ to derive $d_{\rm PHOT}$ (\texttt{d\_kpc}).
We report half the difference between the 84th and 16th percentiles of
the distance distribution as the distance uncertainty (\texttt{d\_kpc\_err}).

\subsection{Applicability and caveats}\label{subsec:caveats} This fiducial-based
likelihood method is intended for RGB stars. As noted by \citet{Huang2019},
applying RGB fiducials to red clump or horizontal branch populations can bias
absolute magnitudes and thus distances. Therefore, users should be aware that
some contamination from non-RGB populations may remain, and the distance
estimates for such contaminants may be biased. We recommend that users apply
additional quality cuts or cross-matches to further purify the RGB sample if
their science case is sensitive to this issue. Additionally, the distance
estimates are anchored to the cluster fiducials and thus inherit any systematics
present in those fiducials, such as zero-point offsets or metallicity-dependent
trends. We validate the distance scale using star clusters, the Sagittarius
stream and external benchmarks in Section~\ref{sec:validation}, but users
should consider
potential systematic uncertainties when interpreting results based on these
distances.

For 29,190 stars in the released sample, the measured metallicity
lies below the lower limit of the fiducial grid
($[\mathrm{Fe/H}]_{\rm CLIP}<-2.5$). These stars can be identified
by selecting \texttt{feh\_clip} $<-2.5$ in the released catalog. If the posterior cannot be normalized numerically, we
adopt the point closest in color on the nearest metallicity sequence
and flag the result (\texttt{flag\_d} $=2$).
This occurs for 12,869 stars in the parent sample, including 60 in
the released sample. For these stars we set \texttt{d\_kpc\_err} to zero. For a further 741 released stars
(\texttt{flag\_d} $=0$), the normalized
posterior peaks at the bright boundary ($M_{i,0}=-3.99$~mag), where both
the 16th and 84th percentiles coincide. The 801 resulting zero
errors do not imply precise distances. We advise excluding these errors
from inverse-variance weighting and checking the sensitivity of distant
subsamples to the grid limits and the distance estimates based on the nearest fiducial grid point.

\needspace{8\baselineskip}
\section{Validation of Distance Estimates}\label{sec:validation}
\subsection{Validation with globular clusters}
\label{subsec:val_gc}
Globular clusters (GCs) are nearly single-distance and single-metallicity
stellar systems. Their member stars therefore provide an external,
population-level benchmark for validating our RGB-based photometric distances
and XP-based metallicities.

We take the cluster centers from version~4 of Baumgardt's
\href{https://people.smp.uq.edu.au/HolgerBaumgardt/globular/}{Galactic Globular Cluster Database}. We adopt the distances of
\citet{BV21}, the mean proper motions of \citet{VB21}, and the half-light
radii $r_h$ and metallicities of \citet{Harris2010}. We then select
candidate members from our XP-selected giant sample with measured distances using three uniform cuts:
\begin{enumerate}
\item Spatial cut: stars within $20\,r_h$ of the GC center;
\item Proper motion cut: $|\mu^{*}_{\alpha}-\mu^{*}_{\alpha,\rm GC}|\le
0.5~\mathrm{mas~yr^{-1}}$ and $|\mu_{\delta}-\mu_{\delta,\rm GC}|\le
0.5~\mathrm{mas~yr^{-1}}$;
\item CMD RGB cut: an automated ridgeline-based RGB selection on the dereddened
PS1 $(g-i)_0$--$i_0$ CMD. We first build an empirical RGB ridgeline by binning the selected stars from steps (i) and (ii) in $i_0$ and taking the median $(g-i)_0$ in each bin, then fit a second-order polynomial $(g-i)_{0,\rm
ridge}(i_0)$ to these medians. Stars are retained if their color residuals
satisfy $|(g-i)_0-(g-i)_{0,\rm ridge}(i_0)| \le 2.5\,\sigma(i_0)$, where
$\sigma(i_0)$ is the standard deviation of the color residuals in
each magnitude bin, with a floor of 0.03~mag. We use 12 equal-width bins
in $i_0$ and estimate the ridgeline and scatter from bins containing at
least eight stars with $(g-i)_0>0.6$. For sparsely populated bins, we
linearly interpolate the scatter between neighboring bins or adopt the nearest
value at the ends of the range.
\end{enumerate}

\begin{figure*}[!htbp]
\centering
\includegraphics[width=\linewidth]{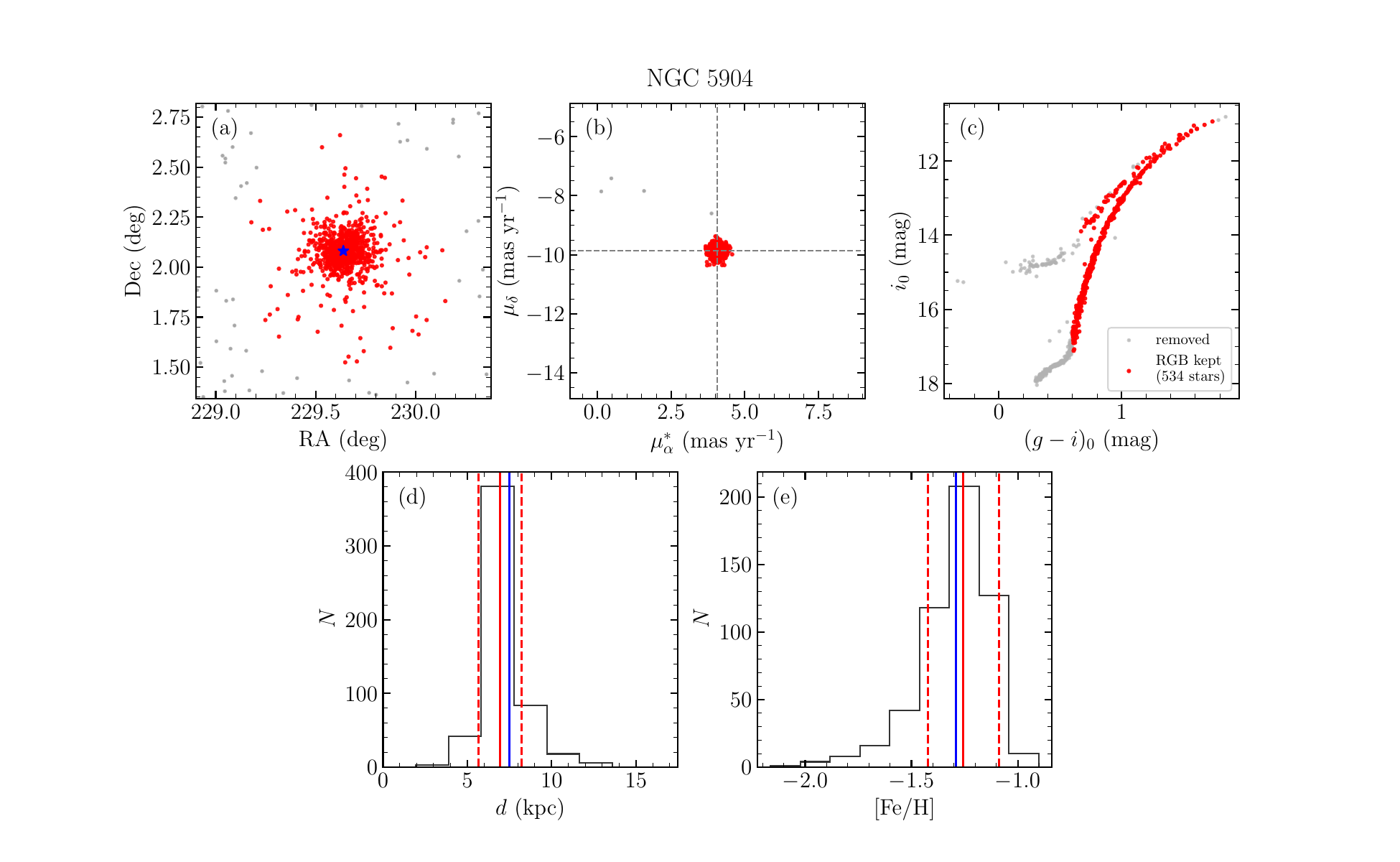}
\caption{Selection
of candidate members of GC NGC\,5904, based on celestial coordinates (panel
(a)), proper motions (panel (b)) and positions on the CMD (panel (c)). The blue
star in panel (a) indicates the central position of NGC\,5904. The dots in panel
(a) are stars within the displayed sky window, with the red dots highlighting
stars within $20\,r_{\rm h}$ of the cluster center. The dots in panel (b) are
stars within $20\,r_{\rm h}$ of the cluster center, i.e., the red dots in panel
(a). The vertical and horizontal dashed lines in panel (b) mark the mean proper
motion of NGC\,5904 in $\mu^{*}_{\alpha}$ and $\mu_{\delta}$, respectively. The dots in panel (c) are stars passing the spatial and proper motion selections (i.e., the red dots in panel (b)), shown in the dereddened PS1 $(g-i)_0$--$i_0$ CMD. An automated
ridgeline-based RGB cut is then applied: stars consistent with the RGB locus
(within a $2.5\sigma$ band around the empirically fitted ridgeline, and with
$(g-i)_0>0.6$) are highlighted in red, while stars rejected by the CMD selection
are shown in gray; the number of retained RGB stars is reported in the legend.
Panels (d) and (e) show the distance and metallicity distributions for the final
RGB member sample. In the last two panels, the red solid line indicates the
median value of the distribution and the red dashed lines mark $\pm1\sigma$ about the median, while the blue solid line indicates the literature
value (distance from \citet{BV21} and metallicity from \citet{Harris2010}) for
NGC\,5904.}
\label{fig:gc_example_ngc5904}
\end{figure*}

As an example, Figure~\ref{fig:gc_example_ngc5904} illustrates the full procedure for NGC~5904, including the spatial (panel (a)), proper motion (panel (b)), and CMD (panel (c)) selections and the resulting distance and metallicity distributions of the final potential members. The median distance and metallicity of the members of NGC 5904 as well as the corresponding uncertainties are consistent with the distance from \citet{BV21} and the metallicity from \citet{Harris2010}, respectively.

\begin{figure}[!htbp]
\centering
\includegraphics[width=\linewidth,height=0.68\textheight,keepaspectratio]{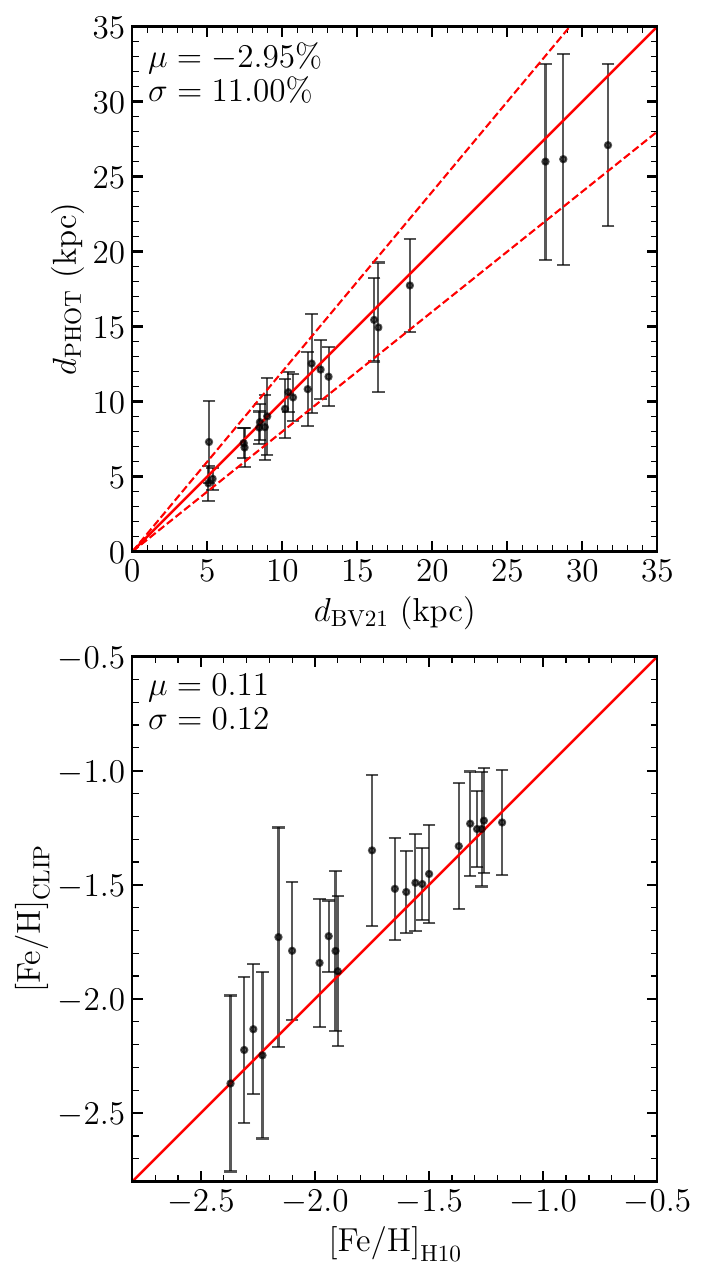}
\caption{Globular cluster validation of our photometric distances
$d_{\mathrm{PHOT}}$ (top panel) and XP-based metallicities
$[\mathrm{Fe/H}]_{\mathrm{CLIP}}$ (bottom panel). We compare the median values against
literature distances from \citet{BV21} and metallicities from \citet{Harris2010}
for GCs with more than 120 final members. In the top-left corner of each panel,
the mean and dispersion of the (relative) differences are reported. The two
red dashed lines in the top panel mark $d_{\mathrm{PHOT}} = 1.2d_{\rm BV21}$ and
$d_{\mathrm{PHOT}} = 0.8d_{\rm BV21}$, respectively.}
\label{fig:GC_d_feh}
\end{figure}

For each GC, we compute the median photometric distance and metallicity of the
final member sample, and use the within-cluster standard deviations to
characterize the spread among members. Table~\ref{tab:GC} lists the 22
clusters with at least 120 final members. Figure~\ref{fig:GC_d_feh} compares
their medians against the literature values. Across the full GC validation
set, we obtain a mean fractional distance offset and dispersion of
$\mu=-2.95\%$ and $\sigma=11.00\%$,
where the fractional residual is defined as
$(d_{\mathrm{PHOT}}-d_{\rm BV21})/d_{\rm BV21}$. For metallicity the
corresponding values are $\mu=+0.11$~dex and $\sigma=0.12$~dex
for $\mathrm{[Fe/H]}_{\rm CLIP}-\mathrm{[Fe/H]}_{\rm H10}$. The mean
distance offset is small compared with the cluster-to-cluster dispersion.

\begin{deluxetable*}{rrrrrrrrrr}
\tabletypesize{\footnotesize}
\tablecaption{Photometric distances and metallicities of GCs compared with the
distances from \citet{BV21} and metallicities from \citet{Harris2010}.\label{tab:GC}}
\tablewidth{0pt}
\tablehead{ Name&$l$&$b$&$\mu_{\alpha *}$&$\mu_{\delta}$&$d_{\rm
BV21}$&$[\mathrm{Fe/H}]$$_{\rm H10}$&$n$& $d_{\mathrm{PHOT}}$&$[\mathrm{Fe/H}]_{\rm CLIP}$\\
&(degree)&(degree)&(mas\,yr$^{-1}$)&(mas\,yr$^{-1}$)&(kpc)&&&(kpc)&\\
(1)&(2)&(3)&(4)&(5)&(6)&(7)&(8)&(9)&(10) }
\startdata
NGC~5904 & 3.86 & $ 46.80$ & $ 4.0730\pm 0.0060$ & $ -9.8720\pm 0.0060$ & $ 7.5\pm 0.1$ & $ -1.3$ & 534 & $ 6.9\pm 1.3$ & $ -1.3\pm 0.2$ \\
Terzan~8 & 5.76 & $-24.56$ & $ -2.4990\pm 0.0090$ & $ -1.5800\pm 0.0060$ & $ 27.5\pm 0.4$ & $ -2.2$ & 124 & $ 26.0\pm 6.5$ & $ -1.7\pm 0.5$ \\
Arp~2 & 8.55 & $-20.79$ & $ -2.3170\pm 0.0120$ & $ -1.4870\pm 0.0100$ & $ 28.7\pm 0.3$ & $ -1.8$ & 210 & $ 26.2\pm 7.0$ & $ -1.3\pm 0.3$ \\
NGC~6809 & 8.79 & $-23.27$ & $ -3.4350\pm 0.0070$ & $ -9.2960\pm 0.0070$ & $ 5.3\pm 0.1$ & $ -1.9$ & 343 & $ 4.9\pm 0.7$ & $ -1.7\pm 0.2$ \\
NGC~6254 & 15.14 & $ 23.08$ & $ -4.7630\pm 0.0110$ & $ -6.6110\pm 0.0110$ & $ 5.1\pm 0.1$ & $ -1.6$ & 306 & $ 4.5\pm 1.2$ & $ -1.5\pm 0.2$ \\
NGC~6218 & 15.72 & $ 26.31$ & $ -0.1980\pm 0.0050$ & $ -6.8040\pm 0.0050$ & $ 5.1\pm 0.1$ & $ -1.4$ & 283 & $ 7.3\pm 2.7$ & $ -1.3\pm 0.3$ \\
NGC~7099 & 27.18 & $-46.84$ & $ -0.7320\pm 0.0080$ & $ -7.3070\pm 0.0070$ & $ 8.5\pm 0.1$ & $ -2.3$ & 125 & $ 8.3\pm 1.1$ & $ -2.1\pm 0.3$ \\
NGC~5466 & 42.15 & $ 73.59$ & $ -5.3360\pm 0.0050$ & $ -0.8090\pm 0.0040$ & $ 16.1\pm 0.2$ & $ -2.0$ & 139 & $ 15.4\pm 2.8$ & $ -1.8\pm 0.3$ \\
NGC~5272 & 42.22 & $ 78.71$ & $ -0.1530\pm 0.0070$ & $ -2.6790\pm 0.0070$ & $ 10.2\pm 0.1$ & $ -1.5$ & 443 & $ 9.5\pm 2.0$ & $ -1.5\pm 0.2$ \\
NGC~7089 & 53.37 & $-35.77$ & $ 3.4450\pm 0.0090$ & $ -2.1770\pm 0.0090$ & $ 11.7\pm 0.1$ & $ -1.6$ & 344 & $ 10.8\pm 2.5$ & $ -1.5\pm 0.2$ \\
NGC~6205 & 59.01 & $ 40.91$ & $ -3.1380\pm 0.0060$ & $ -2.5720\pm 0.0060$ & $ 7.4\pm 0.1$ & $ -1.5$ & 478 & $ 7.2\pm 1.0$ & $ -1.5\pm 0.2$ \\
NGC~7078 & 65.01 & $-27.31$ & $ -0.6480\pm 0.0090$ & $ -3.8010\pm 0.0080$ & $ 10.7\pm 0.1$ & $ -2.4$ & 345 & $ 10.3\pm 1.5$ & $ -2.4\pm 0.4$ \\
NGC~6341 & 68.34 & $ 34.86$ & $ -4.9340\pm 0.0120$ & $ -0.6300\pm 0.0120$ & $ 8.5\pm 0.1$ & $ -2.3$ & 213 & $ 8.6\pm 1.2$ & $ -2.2\pm 0.3$ \\
NGC~288 & 151.29 & $-89.38$ & $ 4.1570\pm 0.0040$ & $ -5.7050\pm 0.0040$ & $ 9.0\pm 0.1$ & $ -1.3$ & 192 & $ 9.0\pm 2.6$ & $ -1.2\pm 0.2$ \\
NGC~1904 & 227.23 & $-29.35$ & $ 2.4700\pm 0.0070$ & $ -1.5990\pm 0.0080$ & $ 13.1\pm 0.2$ & $ -1.6$ & 174 & $ 11.7\pm 2.0$ & $ -1.5\pm 0.2$ \\
NGC~1851 & 244.51 & $-35.04$ & $ 2.1380\pm 0.0080$ & $ -0.6700\pm 0.0080$ & $ 11.9\pm 0.1$ & $ -1.2$ & 206 & $ 12.5\pm 3.3$ & $ -1.2\pm 0.2$ \\
NGC~1261 & 270.54 & $-52.12$ & $ 1.5990\pm 0.0090$ & $ -2.0640\pm 0.0090$ & $ 16.4\pm 0.2$ & $ -1.3$ & 129 & $ 14.9\pm 4.3$ & $ -1.3\pm 0.3$ \\
NGC~4590 & 299.63 & $ 36.05$ & $ -2.7320\pm 0.0050$ & $ 1.7640\pm 0.0050$ & $ 10.4\pm 0.1$ & $ -2.2$ & 169 & $ 10.6\pm 1.3$ & $ -2.2\pm 0.4$ \\
NGC~362 & 301.53 & $-46.25$ & $ 6.6920\pm 0.0090$ & $ -2.5330\pm 0.0090$ & $ 8.8\pm 0.1$ & $ -1.3$ & 224 & $ 8.3\pm 2.2$ & $ -1.2\pm 0.2$ \\
NGC~5824 & 332.55 & $ 22.07$ & $ -1.1930\pm 0.0100$ & $ -2.2280\pm 0.0090$ & $ 31.7\pm 0.6$ & $ -1.9$ & 184 & $ 27.1\pm 5.4$ & $ -1.8\pm 0.3$ \\
NGC~5024 & 332.96 & $ 79.76$ & $ -0.1310\pm 0.0050$ & $ -1.3320\pm 0.0050$ & $ 18.5\pm 0.2$ & $ -2.1$ & 323 & $ 17.7\pm 3.1$ & $ -1.8\pm 0.3$ \\
NGC~5897 & 342.95 & $ 30.29$ & $ -5.4150\pm 0.0060$ & $ -3.3920\pm 0.0060$ & $ 12.6\pm 0.2$ & $ -1.9$ & 241 & $ 12.1\pm 2.0$ & $ -1.9\pm 0.3$ \\
\enddata
\tablenotetext{}{\textbf{Note.}
Column (1) lists the GC name. Columns (2) and (3) give the Galactic longitude
and latitude of the cluster centers adopted from \citet{BV21}. Columns (4) and
(5) report the proper motions taken from \citet{VB21}. Columns (6) and (7)
provide the reference distances \citep{BV21} and metallicities
\citep{Harris2010}. Column (8) gives the number of stars retained as members
after applying the selection criteria described in Section~\ref{subsec:val_gc}.
Columns (9) and (10) report the median photometric distance and metallicity of
the member sample. In these two columns, the values following $\pm$ are the within-cluster standard deviations of individual member measurements. }
\end{deluxetable*}

\subsection{Validation with the Sagittarius stream}\label{subsec:sgr}
As an additional external validation at large distances, we compare our
photometric distance estimates with the Sagittarius (Sgr) stream sample of
\citet{Vasiliev2021} \citepalias{Vasiliev2021}. They construct a Sgr stream
catalog containing both RR Lyrae (RRL) and RGB stars. The RGB sample is built
by combining Gaia DR2 \citep{Gaia2018} astrometry and 2MASS \citep{2MASS}
photometry and selecting stars with appropriate proper motions, colors, and
absolute magnitudes. Their final sample contains
$\sim5.5\times10^4$ RGB candidates.

The distance scale of the RGB sample is anchored to Gaia RR Lyrae stars tracing
the Sgr stream. For each RGB candidate, \citetalias{Vasiliev2021} assign the
median distance of the five nearest RR Lyrae stars on the sky.
Based on the reported individual uncertainties, 83\% of the RGB candidates
have relative distance uncertainties smaller than 10\%. The underlying
RR Lyrae distance scale is also relatively precise: in assessing systematic
effects, \citetalias{Vasiliev2021} associate a 0.05-mag uncertainty in the
RR Lyrae magnitude calibration with an approximately 2.5\% uncertainty in
heliocentric distance. For their dynamical modeling, they conservatively adopt
a 10\% distance uncertainty, noting that the actual measurement uncertainties
are generally smaller. The resulting catalog therefore provides a useful
empirical distance reference for assessing our distance estimates in the
outer-halo regime.

\begin{figure}[!htbp]
\centering
\includegraphics[width=\linewidth]{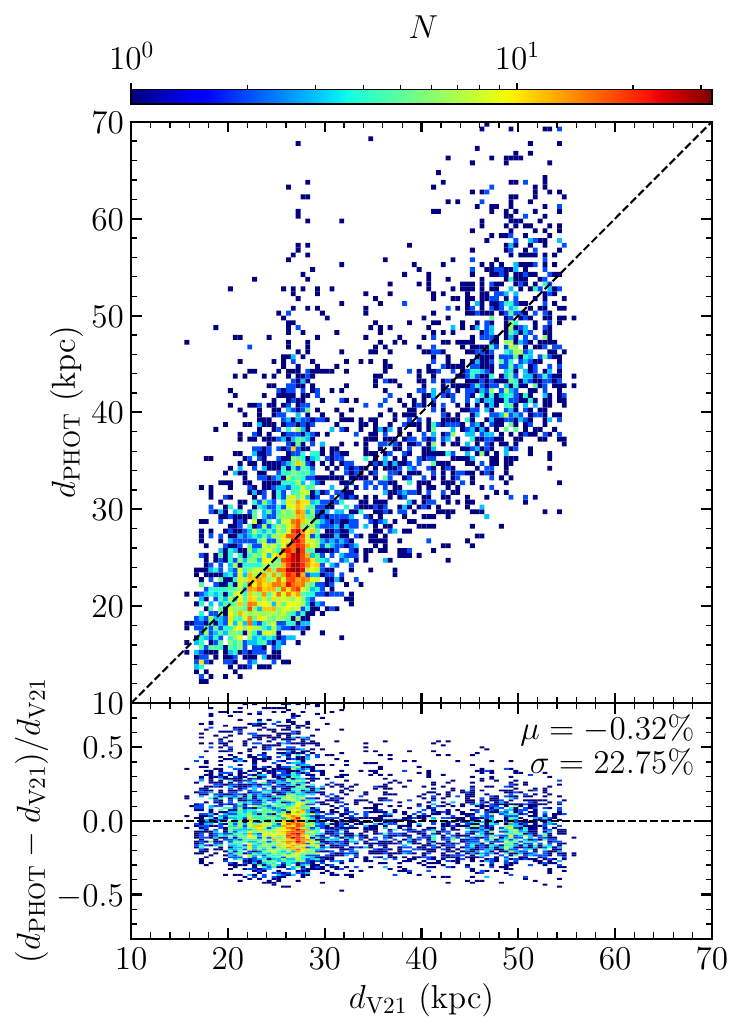}
\caption{Comparison between our photometric distances, $d_{\mathrm{PHOT}}$, and
the distances of Sgr stream RGB stars from \citetalias{Vasiliev2021}. The top
panel shows the two-dimensional number density distribution in the
$d_{\mathrm{V21}}$--$d_{\mathrm{PHOT}}$ plane, with the dashed line indicating
the one-to-one relation. The bottom panel shows the relative distance
difference, $(d_{\mathrm{PHOT}}-d_{\mathrm{V21}})/d_{\mathrm{V21}}$, as a
function of $d_{\mathrm{V21}}$. For the matched sample, the mean and standard
deviation of the relative difference are $\mu=-0.32\%$ and $\sigma=22.75\%$,
respectively.}
\label{fig:Sgr_distance_compare}
\end{figure}

We match the parent catalog to the \citetalias{Vasiliev2021} Sgr
RGB sample. All 7,234 matches have distances on both scales. We compare our
distances, $d_{\mathrm{PHOT}}$, with the distances reported by
\citetalias{Vasiliev2021}, $d_{\mathrm{V21}}$.
The
result is shown in Figure~\ref{fig:Sgr_distance_compare}. The upper panel
presents the two-dimensional distribution in the
$d_{\mathrm{V21}}$--$d_{\mathrm{PHOT}}$ plane. The bulk of the matched stars
follows the one-to-one relation across the range $15<d_{\mathrm{V21}}<55$~kpc,
indicating overall consistency between the two distance scales. The lower panel
shows the relative distance difference,
$(d_{\mathrm{PHOT}}-d_{\mathrm{V21}})/d_{\mathrm{V21}}$, as a function of
$d_{\mathrm{V21}}$. For this matched sample, we obtain $\mu=-0.32\%$ and
$\sigma=22.75\%$. The comparison with the Sgr stream sample therefore
provides an independent test of the accuracy of our distance estimates in the
outer halo.

\needspace{8\baselineskip}
\subsection{External validation with published distance samples}
\label{subsec:val_external}
To further assess the performance of our RGB-based photometric distances beyond
the GC and Sgr tests, we cross-match our catalog with several published
halo giant distance samples: \citet{Xue2014}, \citet{Zhanglan2023} and
\citet{Li2025}.
Distances in \citet{Xue2014} have a median precision of 16\%, while those in \citet{Zhanglan2023} have a typical precision of 11\%. We restrict the comparison to stars at
$d_{\rm ref} > 10$~kpc and $d_{\mathrm{PHOT}} > 10$~kpc, where robust distances are most critical for outer halo
applications and where fiducial-based methods are expected to be less affected
by the steep, densely packed lower RGB region in CMD space.

\begin{figure*}[!htbp]
\centering
\includegraphics[width=\linewidth]{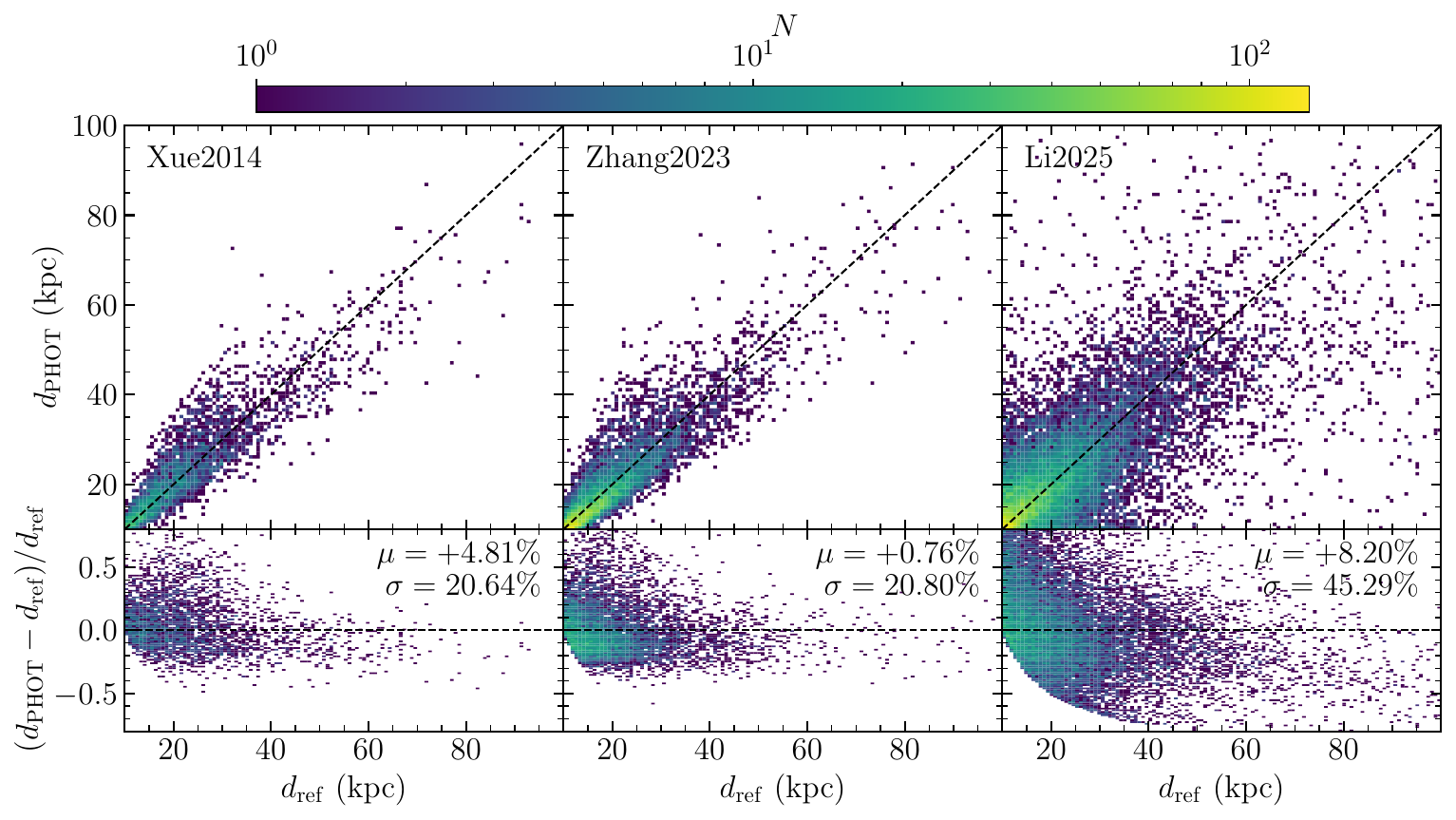}
\caption{ External validation of our photometric distances using three
halo giant distance catalogs of \citet{Xue2014,Zhanglan2023,Li2025}. Each column corresponds to a different
reference catalog, and the comparisons are restricted to cross-matched stars
with $d_{\rm ref}>10$~kpc and $d_{\mathrm{PHOT}}>10$~kpc. Top row: $d_{\rm
PHOT}$ versus the reference distance $d_{\rm ref}$. Bottom row: fractional
residual $(d_{\mathrm{PHOT}}-d_{\rm ref})/d_{\rm ref}$. In each bottom-row panel, the
mean ($\mu$) and dispersion ($\sigma$) of the residual distribution for the
corresponding cross-match are reported. }
\label{fig:dist_comp_lit}
\end{figure*}

Figure~\ref{fig:dist_comp_lit} summarizes the comparisons. For each reference
catalog, we show $d_{\mathrm{PHOT}}$ versus the literature distance $d_{\rm ref}$,
and the corresponding fractional residual $(d_{\mathrm{PHOT}}-d_{\rm
ref})/d_{\rm ref}$, reporting the mean and dispersion of the residual distribution. The
resulting statistics are $\mu=+4.81\%$, $\sigma=20.64\%$ for
3,440 stars \citep{Xue2014}, $\mu=+0.76\%$, $\sigma=20.80\%$ for
8,550 stars \citep{Zhanglan2023}, and $\mu=+8.20\%$,
$\sigma=45.29\%$ for 18,744 stars \citep{Li2025}.

The best agreement is obtained for \citet{Xue2014} and \citet{Zhanglan2023}.
This is expected because both studies derive K giant distances using empirical
cluster fiducials within a Bayesian framework, i.e., a methodology closely
aligned with ours. In particular, the analysis of \citet{Zhanglan2023} explicitly follows the
\citet{Xue2014} procedure for halo K giants. 

The DESI DR1 value-added catalog of \citet{Li2025} provides spectrophotometric
distances for more than $4$ million stars, derived with a neural network trained on
Gaia parallaxes. Because the model is optimized for a broad stellar population
rather than being dedicated to halo K giants, its distance precision for giants
can be substantially worse than methods tuned specifically to RGB/K giant
samples. That study explicitly discusses this point when comparing to \citet{Xue2014}.
This methodological difference plausibly contributes to the relatively large
scatter ($\sigma=45.29\%$) observed in our matched outer halo subset.

\begin{table}[!htbp]
\centering\small\setlength{\tabcolsep}{3pt}
\caption{Sources of radial velocity measurements in the released $d_{\rm PHOT}>10$ kpc RGB catalog.}
\label{tab:rv_sources}
\begin{tabular}{ccc}
\hline
Source & Resolution & $N$ \\
\hline
GALAH DR4/DR3 & 28,000 & 538 \\
APOGEE DR19/DR17 & 22,500 & 7,230 \\
Gaia-ESO DR5.1 & 16,200--47,000 & 759 \\
Gaia DR4 RVS & 11,500 & 125,865 \\
S$^{5}$ DR1 & 10,000 & 2,052 \\
LAMOST DR14/13 MRS & 7500 & 40 \\
DESI DR1 & $2000$--$5500$ & 24,704 \\
SDSS-V DR20/19 BOSS & 1560--2650 & 26,545 \\
LAMOST DR14/13 LRS & 1800 & 12,624 \\
SEGUE (SDSS DR12) & 1800 & 3,839 \\
\hline
In total & -- & 204,196 \\
\hline
\end{tabular}
\end{table}

\needspace{7\baselineskip}
\section{The XP-based RGB catalog}\label{sec:xp_rgb_catalog}

\begin{figure}[!htbp]
\centering
\includegraphics[width=\linewidth]{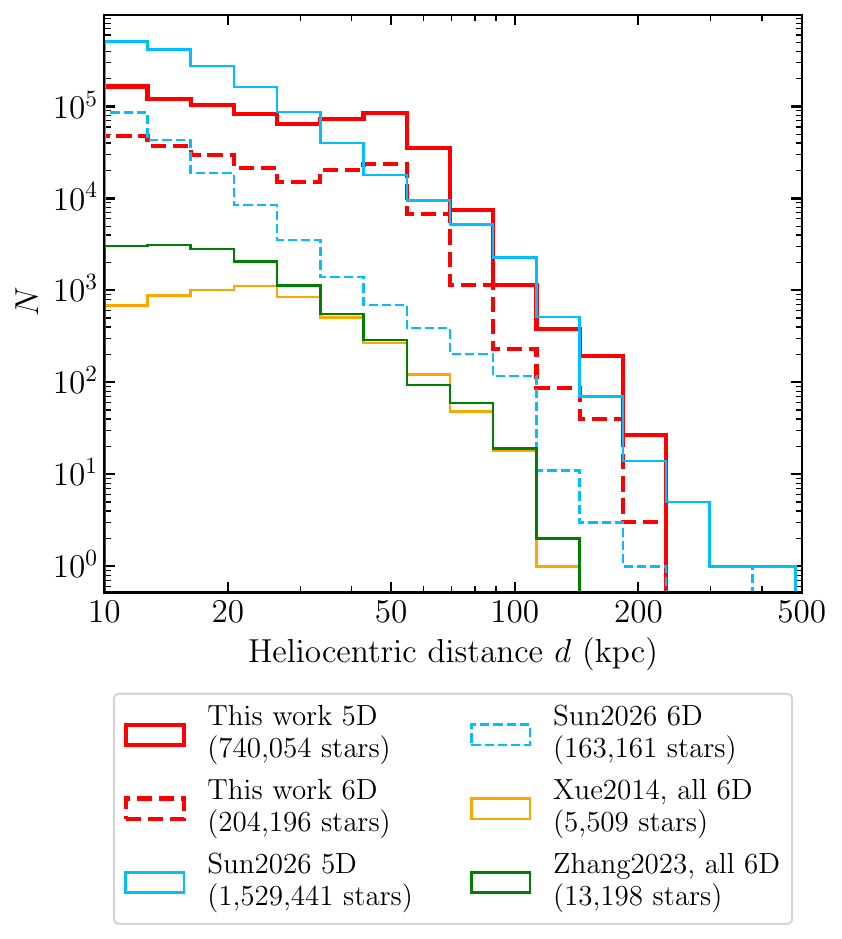}
\caption{Comparison of heliocentric distance distributions for different RGB
distance samples. The red solid histogram shows the 5D RGB sample in this work,
while the red dashed histogram shows the 6D subsample. The blue solid and blue
dashed histograms show the ``final sample'' and its 6D subsample from
\citet{Sun2026}, respectively. The orange solid histogram shows the sample from
\citet{Xue2014} (all 6D), and the green solid histogram shows the sample from
\citet{Zhanglan2023} (all 6D). Each sample is selected using its own heliocentric distances above 10~kpc.}
\label{fig:d_histogram}
\end{figure}

In this paper, we refer to stars with positions, proper motions, and distance
estimates as the 5D sample, irrespective of whether a radial velocity is
available. Stars with additional radial velocity measurements are referred to as
the 6D sample. The released XP-based RGB catalog is restricted to stars whose
fiducial distance satisfies $d_{\rm PHOT}>10$~kpc. The final catalog contains
740,054 stars in the 5D sample, including 204,196 stars in the 6D subsample
(Table~\ref{tab:rv_sources}).

Figure~\ref{fig:d_histogram} compares the distance distributions of several RGB
catalogs. In the outer halo, our XP-based catalog and the ``final sample'' of
\citet{Sun2026} contain broadly comparable numbers of distant RGB stars. The
principal difference between the two catalogs is therefore not their raw sample
size, but their sky coverage. Our catalog provides a continuous footprint over
the entire $|b|>20^\circ$ sky, whereas the final sample of \citet{Sun2026},
constructed by merging the RGB samples selected from
\citet{Huang2022,Huang2023,Huang2024,Huang2026}, retains substantial gaps in its
angular coverage, with approximately one-third of the northern sky remaining
uncovered. The more complete footprint of our catalog avoids the large coverage
gaps and is particularly valuable for studies of large-scale halo structure and
spatially extended substructures. Because we exclude stars with
$d_{\rm PHOT}<10$~kpc, our catalog contains fewer stars near $\sim$10~kpc than the
sample of \citet{Sun2026}.

Figure~\ref{fig:d_histogram} also compares the distance distributions of our
sample and two samples of spectroscopic K giants. Our catalog contains substantially more distant giants than the
spectroscopic K giant samples of \citet{Xue2014} and \citet{Zhanglan2023}.
We find 71,168 candidates with $d_{\rm PHOT}>50$~kpc, including
937 beyond 100~kpc. The largest distance is 231~kpc. Distances beyond $\sim$100~kpc require further dedicated validation and should
be interpreted with caution.

Using the inferred distances, we compute 3D positions in a right-handed
Galactocentric Cartesian coordinate system $(X,Y,Z)$. We adopt a Solar
Galactocentric distance of 8.122~kpc \citep{GRAVITY2018} and a vertical offset
of 20.8~pc above the midplane \citep{Bennett2019}, placing the Sun at
$(X_\odot,Y_\odot,Z_\odot)=(-8.122,0.0,0.0208)$~kpc. In this convention, $X$
increases from the Galactic center toward the antisolar direction, $Y$ points
along Galactic rotation, and $Z$ toward the North Galactic Pole.

Proper motions for all catalog stars are taken from Gaia DR4. For
radial velocities, we compile measurements from a set of spectroscopic surveys,
including GALAH DR3/DR4 \citep{galahdr3,galahdr4}, SDSS/APOGEE
DR17/DR19 \citep{apogeedr17,sdssv,apogeedr19}, Gaia-ESO DR5.1 \citep{gaiaesodr5},
Gaia DR4 RVS \citep{GaiaDR4,SartorettiRVS2026}, S$^{5}$ DR1 \citep{s5dr1},
LAMOST \href{https://doi.org/10.12149/103329}{DR13 v1.0}
and \href{https://doi.org/10.12149/103397}{DR14 v0} (MRS and LRS), DESI DR1 \citep{desidr1},
SDSS-V/BOSS DR20 \citep{SDSS20} and DR19 \citep{sdssv}, and
SDSS/SEGUE DR12 \citep{seguedr12}. When multiple surveys provide radial
velocities for the same star, we give priority to the higher-resolution
dataset. Table~\ref{tab:rv_sources} lists the RV sources and their typical
resolutions. The radial velocities from the different surveys have been placed
on a common zero-point scale defined by the APOGEE radial velocity standard
stars \citep{Huang2018}. For LAMOST LRS and MRS, we adopt the zero-point
corrections of $+4.574$ and $-0.006~{\rm km~s}^{-1}$, respectively,
from \citet{LiRV2023}.

\begin{figure}[!htbp]
\centering
\includegraphics[width=0.88\linewidth]{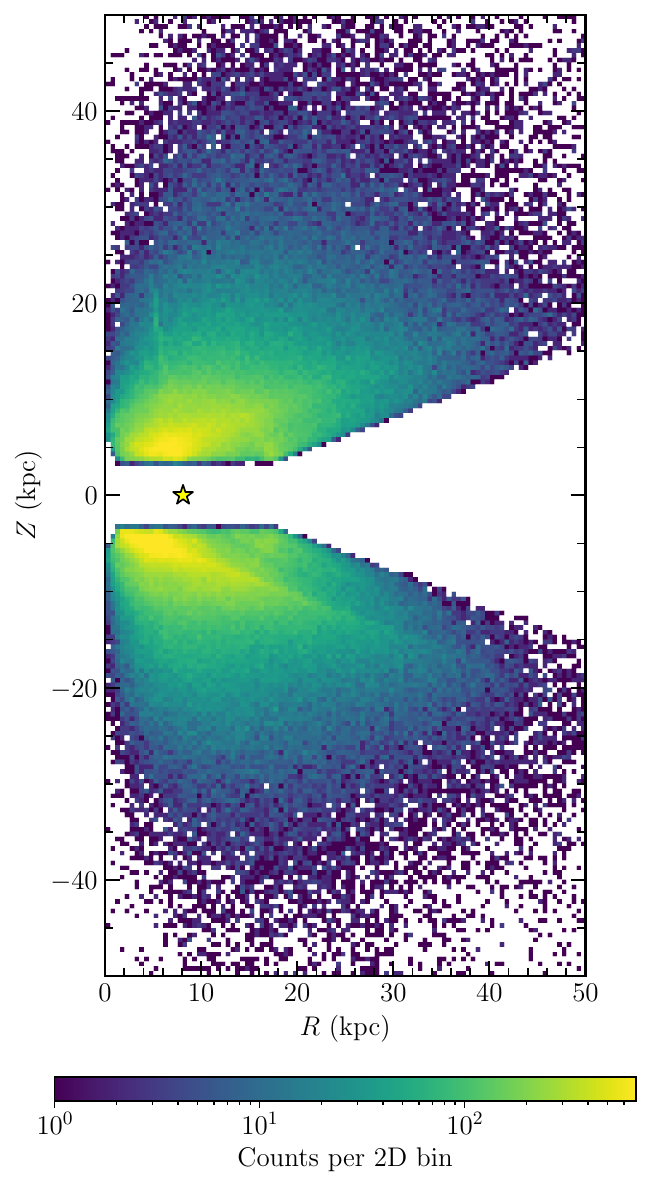}
\caption{
Binned stellar number counts of the XP-based RGB catalog in the Galactocentric
cylindrical $R$--$Z$ plane, where $R=\sqrt{X^2+Y^2}$.
The sample is restricted to stars with
fiducial heliocentric distances $d_{\rm PHOT}>10$~kpc, and sources
flagged as LMC or SMC candidates are excluded.
The map covers $0\le R\le50$~kpc and $-50\le Z\le50$~kpc, with 100 and 200 bins
along the $R$ and $Z$ axes, respectively,
corresponding to a bin size of $0.5\times0.5$~kpc$^2$.
The colors show the number counts on a logarithmic scale.
The Sun is marked by the yellow star at
$(R_\odot,Z_\odot)=(8.122,0.0208)$~kpc.
}
\label{fig:allsample}
\end{figure}

\begin{figure*}[!htbp]
    \centering
    \includegraphics[width=\textwidth]{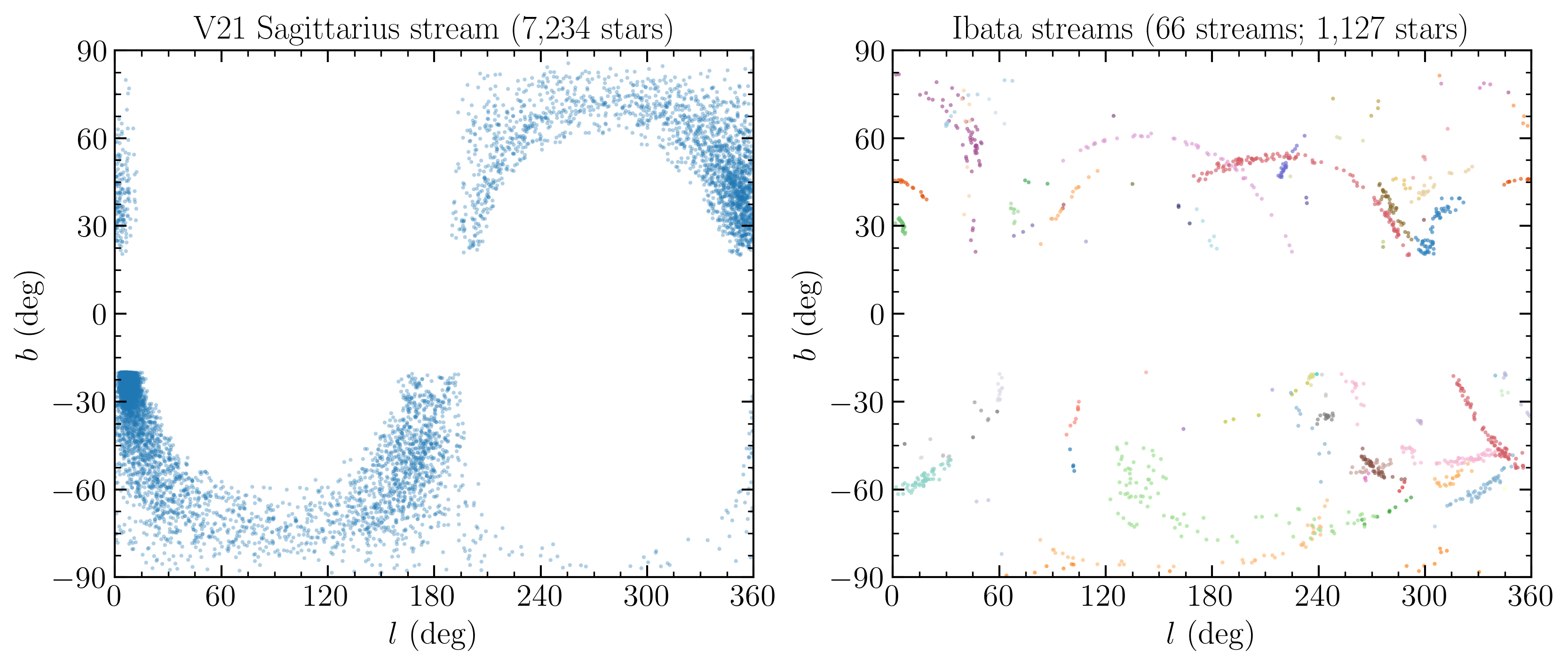}
    \caption{
Known halo substructures in the parent sample before the 10~kpc cut. The left
    panel shows the 7,234 matches to the Sgr stream catalog of
    \citetalias{Vasiliev2021}. The right panel shows 1,127 stars associated
    with 66 streams from \citet{Ibata2024}, of which 35 have at least five
    matched stars. Different
    colors in the right panel denote different streams.
    }
    \label{fig:showcase_streams}
\end{figure*}
The catalog gives both the adopted radial velocity (\texttt{rv}) and
the velocity corrected for the survey zero point
($\texttt{rv\_corr}=\texttt{rv}-\texttt{rv\_offset}$).

We also provide simple flags for sources projected near the Magellanic Clouds.
These flags are intended to identify likely Large Magellanic Cloud (LMC) and Small Magellanic Cloud (SMC) contaminants in the
outer halo RGB catalog, rather than to define complete Magellanic Cloud member
samples. We set \texttt{lmc\_flag}=1 for stars within $16^\circ$ of the LMC center
whose proper motion differences from the LMC systemic motion satisfy
$|\Delta\mu_{\alpha*}|<5$~mas~yr$^{-1}$ and
$|\Delta\mu_{\delta}|<5$~mas~yr$^{-1}$. Similarly, we set
\texttt{smc\_flag}=1 for stars within $12^\circ$ of the SMC center that
satisfy the same proper motion criteria relative to the SMC systemic motion.
For the LMC and SMC we adopt systemic proper motions
$(\mu_{\alpha *},\mu_\delta)$ of $(1.850,0.234)$ and
$(0.797,-1.220)$~mas~yr$^{-1}$, respectively \citep{GaiaDR2MC}. All other stars are assigned a flag value of 0. These broad cuts are designed to provide practical exclusion flags for the
densest LMC/SMC regions; they should not be interpreted as optimized membership
classifications for the Magellanic Clouds.

Using these flags, we visualize the
spatial distribution of
the 494,819 stars remaining in the released catalog after excluding sources with
\texttt{lmc\_flag}=1 or \texttt{smc\_flag}=1.
Figure~\ref{fig:allsample} shows the binned stellar number counts in the
Galactocentric
cylindrical $R$--$Z$ plane.
The broad extent of the sample in cylindrical radius and height illustrates
the distant halo coverage of the XP-based RGB catalog.

Table~\ref{tab:catalog_columns} lists all 30 columns of the released
catalog. We include the surface gravities and metallicities from Paper~I
along with their uncertainties. The Gaia DR4 \texttt{source\_id} links
each star to additional stellar parameters and chemical abundances in Paper~I. This catalog will be made publicly available through both the project website (\url{https://nadc.china-vo.org/data/specclip/}) and Zenodo link (\url{https://zenodo.org/records/25561378}).

\begin{deluxetable*}{lll}
\tabletypesize{\scriptsize}
\newcommand{\catalogrow}[3]{%
\parbox[t]{0.26\textwidth}{\raggedright\texttt{\detokenize{#1}}} &
\parbox[t]{0.60\textwidth}{#2} &
\parbox[t]{0.08\textwidth}{#3}}
\tablecaption{Columns of the Released XP-based RGB Catalog
\label{tab:catalog_columns}}
\tablewidth{0pt}
\tablehead{
\colhead{Field} &
\colhead{Description} &
\colhead{Unit}
}
\startdata
\catalogrow{source_id}
{Gaia DR4 source identifier (64-bit integer)}
{--}\\
\catalogrow{ra / dec}
{ICRS right ascension and declination from Gaia DR4 at J2017.5}
{deg}\\
\catalogrow{pmra / pmdec}
{Gaia DR4 proper motions in right ascension, $\mu_{\alpha *}=\mu_\alpha\cos\delta$, and declination, $\mu_\delta$, respectively}
{mas yr$^{-1}$}\\
\catalogrow{pmra_error / pmdec_error}
{Standard uncertainties of \texttt{pmra} and \texttt{pmdec}, respectively}
{mas yr$^{-1}$}\\
\catalogrow{pmra_pmdec_corr}
{Correlation coefficient between \texttt{pmra} and \texttt{pmdec}}
{--}\\
\catalogrow{xp_snr_mean}
{Mean signal-to-noise ratio of the DR4 XP spectrum, required to exceed 15}
{--}\\
\catalogrow{logg_clip}
{SpecCLIP DR4 surface gravity, $\log g$}
{--}\\
\catalogrow{logg_unc}
{Uncertainty in SpecCLIP surface gravity}
{dex}\\
\catalogrow{feh_clip}
{SpecCLIP DR4 metallicity, $[\mathrm{Fe/H}]$}
{dex}\\
\catalogrow{feh_unc}
{Uncertainty in SpecCLIP DR4 metallicity}
{dex}\\
\catalogrow{g_xpsp / r_xpsp / i_xpsp}
{Synthetic PS1 $g$, $r$, and $i$ AB magnitudes from Gaia DR4 XP spectra, before extinction correction}
{mag}\\
\catalogrow{g_err / r_err / i_err}
{Uncertainties in the synthetic $g$, $r$, and $i$ magnitudes}
{mag}\\
\catalogrow{d_kpc}
{Heliocentric distance $d_{\rm PHOT}$ from the peak of the absolute-magnitude posterior using the RGB fiducials of \citet{Huang2019}}
{kpc}\\
\catalogrow{d_kpc_err}
{Half the width of the central 68\% credible interval in distance (see Section~\ref{subsec:caveats} for zero values)}
{kpc}\\
\catalogrow{flag_d}
{Distance estimation status. 0 indicates a normalized posterior,
1 indicates invalid input data (absent from this catalog), and
2 indicates a distance estimate based on the nearest fiducial grid point}
{--}\\
\catalogrow{rv / rv_corr}
{Adopted line-of-sight velocity before and after subtraction of the survey offset, respectively}
{km s$^{-1}$}\\
\catalogrow{rv_err}
{Reported velocity uncertainty. For APOGEE DR17 we use \texttt{VSCATTER} and substitute a positive \texttt{VERR} when the scatter is zero}
{km s$^{-1}$}\\
\catalogrow{rv_source}
{Source survey of the adopted radial-velocity measurement}
{--}\\
\catalogrow{rv_warn}
{DESI \texttt{RVS\_WARN} bit mask for an adopted DESI velocity. Zero for all other sources}
{--}\\
\catalogrow{rv_offset}
{Velocity offset subtracted from the adopted velocity, including the sign conversion for LAMOST}
{km s$^{-1}$}\\
\catalogrow{lmc_flag / smc_flag}
{Flags for likely LMC and SMC contaminants, respectively, defined in Section~\ref{sec:xp_rgb_catalog}; 1 indicates a flagged source and 0 otherwise}
{--}\\
\enddata
\end{deluxetable*}

\needspace{7\baselineskip}
\section{Showcase: Known Halo Substructures}
\label{sec:showcase_substructures}
Figure~\ref{fig:showcase_streams} shows the sky distribution of known
stream members in the parent sample, before the distance cut.

In the left panel, the 7,234 Sgr candidates matched to
\citetalias{Vasiliev2021} trace the leading arm and the trailing arm, one in each Galactic
hemisphere. The gap at low latitudes reflects our $|b|>20^\circ$
selection. All 7,234 stars remain in the released catalog.

The right panel shows the 1,127 matches to 66 streams in
\citet{Ibata2024}, with a different color for each stream. 

\begin{figure*}[t]
    \centering
    \begingroup
    \includegraphics[width=0.70\textwidth]{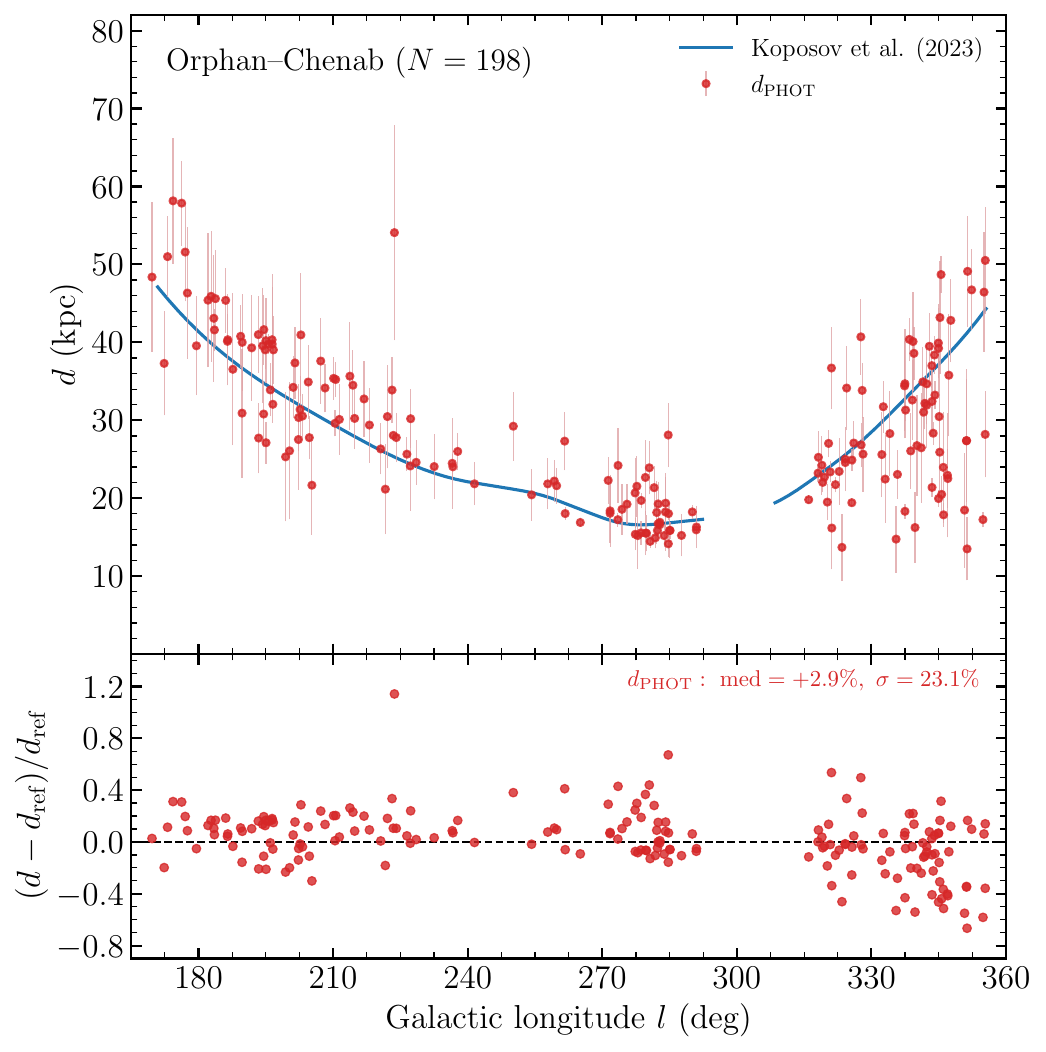}
    \caption{Distance validation with the Orphan--Chenab stream.
    Both panels show Galactic longitude $l$ in degrees on the horizontal
    axis. In the upper panel, red points and error bars show the photometric
    distances $d_{\rm PHOT}$ and their uncertainties for the 198 candidates
    matched to \citet{Ibata2024}. The blue curve shows
    the RR Lyrae distance track of \citet{Koposov2023}. We leave the
    interval with weak RR Lyrae constraints unconnected.
    The lower panel shows the fractional residuals relative to the track
    evaluated at each star's stream longitude $\phi_1$. The black dashed line
    marks zero residual. The annotation gives the median and standard
    deviation for all 198 candidates.
    }
    \label{fig:orphan_distance}
    \endgroup
\end{figure*}

\begingroup
\subsection{A distance check with the Orphan--Chenab stream}
\label{subsec:orphan_distance}
The match to \citet{Ibata2024} identifies 198 Orphan--Chenab candidates
in the parent sample. All fall within the domain of the reference track
and have $d_{\rm PHOT}>10$~kpc.
We adopt the RR Lyrae distance-modulus track measured by
\citet{Koposov2023}, whose distance scale is independent of our RGB fiducial
estimates. We reconstruct their natural cubic spline from the published
mean distance-modulus nodes, evaluate it at each candidate's stream
longitude, and convert the distance modulus to heliocentric distance,
$d_{\rm ref}/{\rm kpc}=10^{(m-M)/5-2}$. We leave the track unconnected over
$-10^\circ<\phi_1<20^\circ$, where the RR Lyrae constraints are weak.
The reference distances span 16.6--47.1~kpc.

Figure~\ref{fig:orphan_distance} compares our photometric distances
with the RR Lyrae track as a function of Galactic longitude $l$.
The fractional residuals $(d_{\rm PHOT}-d_{\rm ref})/d_{\rm ref}$
have a median of $+2.9\%$ and a standard deviation of $23.1\%$.
For the 100 candidates with $d_{\rm ref}\geq30$~kpc, the median
residual is $-0.7\%$. The scatter includes uncertainties in the
photometric distances and the reference track, the line-of-sight
depth of the stream, and possible contamination among the candidates.
\endgroup

\section{Summary}
\label{sec:summary}

We have constructed a large catalog of distant halo RGB candidates
covering the full $|b|>20^\circ$ sky by combining surface gravities and metallicities
from Paper~I with PS1 photometry that we synthesized from Gaia DR4
BP/RP mean spectra. We tested the $\log g_{\rm SpecCLIP}<3$ selection over the
full range of XP surface gravities for stars with
$[\mathrm{Fe/H}]_{\rm CLIP}<-1$ and $\mathrm{S/N}_{\rm XP}>15$.
Relative to spectroscopic giants with $\log g_{\rm spec}<3.5$, the
selection yields a purity of 97.9\% and a completeness of 93.7\%
in APOGEE DR19. The corresponding values in GALAH DR4 are 99.5\%
and 83.7\%.

For the selected RGB candidates, we derive distances using
metallicity-dependent empirical RGB fiducials in the PS1 system. The method uses
the dereddened XP-based PS1 color and the SpecCLIP metallicity to infer the
posterior distribution of the absolute magnitude, and hence the heliocentric
distance. Because fiducial-based RGB distances are less discriminating in the
nearby, steep, and densely populated part of the RGB in CMD space, we restrict the released catalog to stars with fiducial distances $d_{\rm PHOT}>10$ kpc.

We validate the distance scale using globular clusters, Sgr stream
RGB stars, and published halo giant catalogs. The mean fractional
distance residual for the 22 globular clusters is $-2.95\%$, with a
standard deviation of $11.00\%$. The mean fractional residual for Sgr
is $-0.3\%$ with a dispersion of $22.7\%$. For the
K giants in \citet{Xue2014} and \citet{Zhanglan2023}, the mean
residuals are $+4.8\%$ and $+0.8\%$, with dispersions of $20.6\%$
and $20.8\%$, respectively. The comparison with \citet{Li2025} gives
a larger mean residual of $+8.2\%$ and a dispersion of $45.3\%$.

The final XP-based RGB catalog contains 740,054 stars with positions,
proper motions, and distance estimates, which we refer to as the 5D
sample. We also provide the SpecCLIP surface gravity and metallicity
and their uncertainties for each star. A total of 204,196 stars have
radial velocity measurements
compiled from major spectroscopic surveys and Gaia RVS and form the 6D
subsample. A key advantage of the catalog is its sky coverage: it provides continuous coverage over the full $|b|>20^\circ$ sky, whereas existing narrow/medium-band
photometric RGB compilations retain substantial gaps in their sky coverage,
particularly in the northern sky. This contiguous footprint is especially
valuable for mapping large-scale halo structure and spatially extended
substructures.

We provide practical flags for sources projected near the LMC and SMC, enabling
users to remove likely Magellanic Cloud contaminants when studying the Milky Way
halo. After excluding these flagged sources, the catalog retains wide-area, distant halo coverage.

Cross-matches with \citetalias{Vasiliev2021} and \citet{Ibata2024}
identify 7,234 Sgr candidates and 846 stars associated with 45
streams, respectively, in the released sample. These counts show that the XP-based RGB catalog contains a substantial
population of stars associated with known halo substructures, and therefore
provides a promising dataset for future searches for new streams and
outer halo overdensities.

As a separate distance test, we compare 198 Orphan--Chenab candidates
from the parent sample to the RR Lyrae distance track. The median
fractional residual is $+2.9\%$ and the standard deviation is $23.1\%$.

The catalog combines a homogeneous XP-based photometric system,
metallicity-dependent RGB distances, Gaia DR4 proper motions, and a large
radial velocity subsample. It provides tracers for mapping halo
substructures, selecting distant spectroscopic targets,
and constructing chemodynamical samples for studies of the Milky Way mass
distribution and assembly history. Multi-epoch imaging from Rubin/LSST \citep{LSST}
and Roman \citep{RomanGaia2026} could improve proper motions for distant
halo giants. Spectroscopy from WEAVE \citep{WEAVE}, 4MOST \citep{4MOST},
and MOONS \citep{MOONS} could extend radial velocity coverage.

\noindent {\bf Acknowledgments}
This work was supported by the National Key R\&D Programme of China (Grant Nos. 2024YFA1611903 and 2025YFF0510603), the National Natural Science Foundation of China (NSFC Grant No. 12422303), the Young Scholar Program of Beijing Academy of Science and Technology (24CE-YS-08) and the Beijing Natural Science Foundation (No. 1242016). X.Z. has been supported by a grant from Schmidt Sciences.

This work has made use of data from the European Space Agency (ESA) mission \textit{Gaia} (\url{https://www.cosmos.esa.int/gaia}), processed by the \textit{Gaia} Data Processing and Analysis Consortium (DPAC; \url{https://www.cosmos.esa.int/web/gaia/dpac/consortium}). Funding for DPAC has been provided by national institutions, in particular those participating in the \textit{Gaia} Multilateral Agreement.

\bibliography{sample631}{}
\bibliographystyle{aasjournal}

\end{document}